\documentclass[sigconf]{acmart}
\usepackage{multirow}
\usepackage{soul}

\AtBeginDocument{%
  }

\copyrightyear{2027}
\acmYear{2027}
\setcopyright{cc}
\setcctype{by}
\acmConference[CHI EA '27]{Proceedings of the Extended Abstracts of the 2027 CHI Conference on Human Factors in Computing Systems}{May 10--14, 2027}{Pittsburgh, PA, USA}
\acmBooktitle{Proceedings of the Extended Abstracts of the 2027 CHI Conference on Human Factors in Computing Systems (CHI EA '27), May 10--14, 2027, Pittsburgh, PA, USA}
\acmDOI{10.1145/3856832.3871971}
\acmISBN{979-8-4007-3073-3/2027/05}

\begin{document}


\title{Tacit Data Work: Eliciting Expertise in Human-Agent Collaborative Data Work}


\author{Kashif Imteyaz}
\orcid{0009-0009-9643-4578}
\affiliation{%
  \institution{Northeastern University}
  \country{United States of America}
}
\email{imteyaz.k@northeastern.edu}


\author{Aditya Ponnada}
\orcid{-}
\affiliation{%
  \institution{MongoDB}
  \city{Boston}
  \country{United States of America}
}
\email{aditya1990.p@gmail.com}

\author{Eric Umuhoza}
\orcid{0000-0002-2451-8897}
\affiliation{%
  \institution{Carnegie Mellon University Africa}
  \city{Kigali City}
  \country{Rwanda}
}
\email{eumuhoza@andrew.cmu.edu}

\author{Amedeo Pachera}
\orcid{0009-0008-4051-6008}
\affiliation{%
  \institution{Lyon 1 Université Claude Bernard, CNRS LIRIS}
  \city{Lyon}
  \country{France}
}
\email{amedeo.pachera@univ-lyon1.fr}

\author{Andrea Mauri}
\orcid{0000-0002-1263-4575}
\affiliation{%
  \institution{Lyon 1 Université Claude Bernard, CNRS LIRIS}
  \city{Lyon}
  \country{France}
}
\email{andrea.mauri@univ-lyon1.fr}

\author{Audrey Serna}
\orcid{0000-0003-1468-9761}
\affiliation{%
  \institution{INSA Lyon, CNRS, LIRIS}
  \city{Lyon}
  \country{France}
}
\email{audrey.serna@insa-lyon.fr}

\author{Senjuti Basu Roy}
\orcid{0000-0003-3475-8138}
\affiliation{%
  \institution{New Jersey Institute of Technology}
  \country{United States of America}
}
\email{senjutib@njit.edu}

\author{Cecily Morrison}
\orcid{-}
\affiliation{%
  \institution{Microsoft Research}
  \country{United Kingdom}
}
\email{cecilym@microsoft.com}

\author{David A. Shamma}
\orcid{0000-0003-2399-9374}
\affiliation{%
  \institution{Northeastern University}
  \country{United States of America}
}
\email{aymans@acm.org}



\renewcommand{\shortauthors}{Imteyaz et al.}

\begin{abstract}
Data work depends on domain knowledge that experts often struggle to articulate: practitioners and community members recognize when a record is anomalous, an annotation is wrong, or a depiction is inappropriate, yet the basis for these judgments often remains tacit or embodied. As LLMs and agents take on more data work, this knowledge becomes necessary to guide their behavior, and eliciting it poses a metacognitive challenge. Experts must articulate the contextual knowledge behind their judgments and assess which parts of it the agent's decisions reflect; however, agents produce plausible outputs without revealing which distinctions they failed to capture. This workshop examines how tacit knowledge can be surfaced during data collection and curation, annotation, and synthetic data generation, how gaps in an agent's understanding become visible, and how elicited guidance is revised as practices evolve. The workshop will produce a taxonomy of elicitation breakdowns and a set of design sketches, to be synthesized into design principles for human-AI data work after the event.

\end{abstract}

\ccsdesc[300]{Human-centered computing~HCI theory, concepts and models}
\ccsdesc[500]{Human-centered computing~Natural language interfaces}
\ccsdesc[500]{Human-centered computing~Collaborative interaction}
\ccsdesc[300]{Information systems~Data management systems}

\keywords{Tacit Knowledge, Knowledge Elicitation, Human–Agent Collaboration, Data Work, Metacognition, Synthetic Data Generation}


\maketitle

\section{Motivation}

Autonomous agents powered by large language models (LLMs) can plan across multiple steps, invoke tools, and execute workflows with limited human intervention~\cite{zou2025llmhas}. Recent systems demonstrate this shift in data-intensive work. Autonomous data-science agents can acquire and reuse executable skills across tasks~\cite{yang2026evods}, while agentic architectures for data governance can plan and debug workflows with limited oversight~\cite{liu2025datagovbench}. These systems change how people participate in data work. When an LLM executes individual requests, users can inspect its output before deciding what to do next. When an agent carries out several connected tasks, users must decide which decisions require review and what information they need to assess the agent's work. Human--agent alignment research has begun examining how users understand and manage these interactions~\cite{goyal2024agents}. 

Data workflows raise a further question: how can people communicate domain knowledge to an agent and inspect how that knowledge is represented and applied?

Data-intensive work often involves people with different expertise and responsibilities. Collection, cleaning, integration, annotation, and analysis require decisions informed by knowledge of the context and intended use of the data. Differences in terminology can complicate integration across sources~\cite{Schmitt2011Data}, while limited transparency can affect how people interpret automated results~\cite{VanRooy2024Human,bach2024unpacking,goyal2016translucence}. Communicating technical findings to people outside the relevant domain creates additional difficulties~\cite{islam2022,schroder2023telling}. LLMs are already used throughout these workflows: generating queries and extracting information during collection~\cite{berkane2025llm,Aubin2025llmresearcher,siu2024atlas}, proposing corrections during cleaning~\cite{zhang2024data,biester2024llmclean}, aligning entities across sources~\cite{nan2024zero}, generating annotations~\cite{frohling2024,zhu2024,wang2024,li2024_2,he2024}, producing synthetic data~\cite{long2024}, and supporting data analysis~\cite{vargas2021,Yuan2023,ZhuCNNXHWMWZTL24}. As these capabilities are connected into longer workflows, decisions made at one stage can shape what subsequent stages produce. A distinction omitted during collection, for example, may affect how records are annotated or represented in generated data.

Existing theories of human collaboration provide starting points for examining these interactions. Distributed cognition explains how work is accomplished through the movement of representations across people and artifacts~\cite{hollan2000distributed}. Common ground concerns how collaborators establish shared understanding through evidence that their contributions have been understood~\cite{klein2005common, imteyaz2024gigsense, agentmediation}. Coactive design examines how interdependence shapes the information and coordination needed for joint work~\cite{Johnson2014CoactiveDesign}. These perspectives help explain how collaborators coordinate their contributions and respond when understanding breaks down \cite{collaborativeagent}. Agentic workflows introduce a particular difficulty for applying them: an agent may continue executing a task even when important domain knowledge has never been communicated. The resulting output may appear plausible \cite{imteyaz2026design}, giving the expert little indication that a relevant distinction was missed. 

We approach this problem through the elicitation of tacit and embodied knowledge. Experts often apply knowledge through situated judgments without having to express the underlying criteria. During annotation, an expert might correct an inappropriate label based on their understanding of the case; during curation, they might exclude an anomalous record that would appear acceptable under a general validation rule; and when reviewing generated data, they might reject an inappropriate depiction without being able to state which property it violates. When experts inspect each output, these judgments can guide the immediate correction. The underlying knowledge, however, may remain unavailable to the system. An agent that subsequently encounters a similar case may repeat the error because it has received the correction without enough information to apply the expert's judgment elsewhere.

Agentic execution makes this limitation consequential across a workflow. An expert may review selected outputs while the agent makes other decisions independently. Knowledge that would ordinarily be applied during review must therefore be elicited early enough to guide those decisions. Yet experts may have difficulty anticipating which distinctions an agent will need, particularly when their knowledge is developed through experience and applied in response to specific cases. The problem extends beyond expressing what the expert knows. The interaction must also provide evidence that the system has captured the relevant knowledge. Without that evidence, an expert may discover an omission only after it has affected later stages of the workflow.

Metacognition, which concerns how people monitor and regulate their own knowledge and performance~\cite{flavell1979metacognition,nelson1990metamemory}, provides a lens for examining how experts recognize and respond to these gaps. Recent HCI research has examined the metacognitive demands of generative AI use, including how users monitor their understanding and evaluate AI-supported work~\cite{advaitmetacognitive}. Research on AI-mediated upskilling shows that workers must verify AI-generated learning content and find ways to demonstrate the skills they acquire \cite{imteyaz2026upskilling}. In our setting, experts must assess what they can articulate about their domain knowledge and whether they have enough evidence to judge how the model is applying it. 
The workshop will examine how interfaces can elicit tacit knowledge across three areas of the data pipeline, which differ in how much of an expert's judgment can be related to an instance in view. These includes, data collections, annotation and data generation (\S\ref{sec:areas}).


Across these settings, the workshop will examine how experts can communicate knowledge they ordinarily apply through practice and how systems can provide evidence of whether that knowledge has been captured. It will also address cases where experts disagree about the appropriate representation of data or where community judgments change over time. Such knowledge may need to be negotiated before it is encoded into system guidance and revised as practice develops. The workshop will use these discussions to develop a taxonomy of elicitation breakdowns and design sketches to support knowledge elicitation across data workflows, and identify where existing theories of human-AI collaboration require further development to account for knowledge that remains unstated during agentic execution.

\subsection{Areas and themes of the workshop}
\label{sec:areas}

The first edition of the workshop~\cite{pachera2026co} examined how LLMs reshape collaboration in data work through lenses such as interdependence, common ground, sensemaking, and transparency; a recurring challenge concerned how practitioners communicate their knowledge in forms a system can act on, and assess whether it is applied appropriately. The second edition focuses on this challenge across three areas of data work, which involve situated judgments that are difficult to communicate to an agent but offer different opportunities to identify missing knowledge.

\begin{itemize}
\item  \textbf{Data collection and curation.} Decisions about what to gather, retain, or exclude shape what a dataset can represent, and depend on contextual knowledge about the domain and the populations in the data~\cite{sambasivan2021everyone}. LLMs assist with extraction and organization~\cite{berkane2025llm,siu2024atlas}, but experts must determine which distinctions guide them. An expert can inspect a collected record and explain its exclusion; however, records that an automated process omits never become available for inspection. Elicitation must therefore help experts communicate selection criteria before collection and identify gaps in the resulting dataset, including cases that existing criteria overlook.

\item \textbf{Data annotation.} LLMs increasingly generate labels that humans review or combine with human annotations~\cite{frohling2024,zhu2024,wang2024,he2024}. Annotation offers a concrete setting for elicitation, because experts can inspect an instance and explain why a proposed label is inappropriate. However, a correction does not communicate why it was needed or how the same judgment applies to other cases. We will examine how interfaces help experts articulate the basis for their corrections, verify that a model applies that guidance consistently, and recognize gaps in their explanations when the model meets a case the guidance does not address.

\item \textbf{Synthetic data generation.} LLMs are also being used for data generation~\cite{long2024}. However, unlike annotation, where an existing instance provides a starting point for explaining a judgment, synthetic generation requires experts to anticipate relevant properties before they have a generated instance to correct. An omitted distinction may also affect many instances in a generated corpus. We will examine techniques that help experts articulate requirements before generation and use subsequent examples to identify knowledge that remains unstated.
\end{itemize}

Across these areas, the workshop examines three connected challenges: surfacing tacit knowledge, identifying gaps in captured knowledge, and keeping elicited knowledge open to disagreement and revision.

\subsubsection{Eliciting Tacit and Embodied Knowledge Across the Data Pipeline} The three areas differ in what an elicitation interface can ask experts to do. In data collection and curation, experts must communicate what should be represented and which distinctions matter before those decisions are encoded in a dataset. During annotation, experts can explain their judgments with a specific instance in view. Synthetic data generation presents a different challenge because experts must specify relevant properties before an instance exists for them to inspect or correct. Experts often recognize an inappropriate output without being able to articulate the reasoning behind their judgment. Such reasoning is metacognitive, as experts must monitor what they can and cannot articulate about their own knowledge~\cite{flavell1979metacognition,nelson1990metamemory}, and use that assessment to decide what to elicit next. We will examine which forms of interaction help experts surface this knowledge, and where additional support is needed when examples alone are insufficient.

\subsubsection{Making Missing Knowledge Visible and Supporting Repair} An agent can produce a plausible output while omitting a distinction that matters to an expert. Drawing on common ground and distributed cognition~\cite{hollan2000distributed,klein2005common}, we will explore interactions that expose these mismatches- e.g., inspecting an agent's restatement of guidance, comparing decisions across contrasting cases, and examining exceptions - and help experts judge when further explanation or review is needed. Since prior research identifies gaps between generated design rationales and implementation~\cite{imteyaz2026design} and difficulties in automatically applying community-informed evaluation criteria~\cite{johnson2026cultural}, we will also examine what counts as evidence that elicitation has worked: whether guidance captures relevant expertise and whether an agent applies it appropriately, assessed through additional cases, expert judgments, and downstream effects on data quality. This evidence also serves the expert's own metacognitive judgment, that is whether they have sufficient grounds to trust that a distinction already communicated has been understood~\cite{advaitmetacognitive,harimetacogntion}.

\subsubsection{Leveraging Diversity and Conflicts in Elicited Knowledge}
Expert feedback in data work typically assumes a single ground truth, yet disagreement is inevitable when multiple specialists collaborate with AI. Rather than discarding divergent views as noise, treating them as signal \cite{wan2023everyone} captures vital epistemic uncertainty (incomplete evidence) and normative pluralism (differing values and priors) \cite{schaekermann2018resolvable}.
This workshop explores how to operationalize expert diversity across data tasks. We will investigate interactive tools that map the knowledge space rather than default to scalar aggregation or outlier pruning, and design lightweight elicitation and interface scaffolding that unpacks disagreement without fatigue \cite{chen2023judgment}. Finally, we will examine the downstream impact on data workflows, exploring how preserving pluralistic feedback enables steerable policies, calibrated uncertainty, and more transparent human-AI decision-making. We will also examine how preserved disagreement is revisited as community judgments change and practice develops.

\section{Organizers}


\noindent\textbf{Kashif Imteyaz}  is a Ph.D. candidate in Computer Science at Northeastern University. His research focuses on building human-AI collaborative tools to enhance sensemaking and collaboration for knowledge workers. 
(\url{https://www.kimteyaz.com/})

\noindent\textbf{Aditya Ponnada}  is a Staff Researcher at MongoDB working on human-centered AI evaluation, including expert-grounded benchmarks for coding agents. He has developed tools for eliciting subjective human feedback, such as micro-EMA ($\mu$EMA) and the Signaligner Pro AI-assisted labeling tool. (\url{https://adityaponnada.github.io/})


\noindent\textbf{Eric Umuhoza} is an Assistant Teaching Professor at Carnegie Mellon University Africa. His research in societal computing integrates data science, user interaction design, and software engineering to address societal challenges. (\url{https://www.africa.engineering.cmu.edu/about/contact/directory/bios/umuhoza-eric.html}) 


\noindent\textbf{Amedeo Pachera} is a Ph.D candidate in Computer Science at UCBL affiliated with the CNRS LIRIS Lab. His research focuses on interactive algorithms, involving  users in understanding and manipulating data, for data quality and data analysis.  
(\url{https://pake97.github.io/}) 

\noindent\textbf{Andrea Mauri} is a Professor at UCBL, affiliated with the CNRS LIRIS Lab. He investigates how to integrate human factors in computational methods to design, develop and deploy data-intensive applications.
(\url{https://andreamauri.me}) 

\noindent\textbf{Audrey Serna} is an Associate Professor at INSA Lyon affiliated with the CNRS LIRIS Lab, with a Ph.D. in Cognitive Science and Computer Science. Her research focuses on designing adaptive interactive systems that support human expertise, motivation, and collaboration.
(\url{https://perso.liris.cnrs.fr/aserna/}) 

\noindent\textbf{Senjuti Basu Roy} is the Panasonic Endowed Chair in Sustainability and a Professor of Computer Science at the New Jersey Institute of Technology (NJIT). Her research focuses on designing data management techniques that judiciously integrate humans into the computational loop. ( \url{https://web.njit.edu/~senjutib/})

\noindent\textbf{Cecily Morrison} is a Senior Principal Research Manager in Equitable AI at Microsoft Research Cambridge. She co-leads the Teachable AI Experience team (TAI X) which aims to innovate new human-AI interactions that bring us to a more inclusive society. (\url{https://www.microsoft.com/en-us/research/people/cecilym/})

\noindent\textbf{David A. Shamma} is Director of Computing Programs and a Professor at Northeastern University (Oakland Campus), with 20 years of industry research experience in AI and HCI at NASA, Yahoo, FXPAL, and Toyota. He has also served as General Co-Chair of CHI 2026. A Distinguished Member of the ACM and Senior Member of IEEE, he holds a Ph.D. in Computer Science from Northwestern University. (\url{https://shamur.ai/})

\section{Workshop Activities}



The first edition attracted $\sim$60 participants across HCI, data management, and related areas, with 20 accepted submissions. We aim for approximately 50 participants, recruited through the ACM SIGCHI and SIGMOD mailing lists, and the organizers' networks. From the submissions, the organizers distill a set of elicitation cases, concrete instances where domain knowledge failed to reach a system, organized across the three areas of \S\ref{sec:areas}, which guide the hands-on exercise.

We propose a workshop composed of two sessions following the schedule in Table~\ref{table:schedule}. The first session addresses the elicitation of tacit and embodied knowledge across the data pipeline. We will organize approximately 50 participants into nine groups of 5--6, with three groups assigned to each of the three data-work areas. Each group will work on a case prepared by the organizers from accepted submissions. One organizer will facilitate each group, while a participant will serve as the note-taker. Using a shared worksheet, groups will examine the case, compare their judgments, identify the contextual knowledge informing them, and assess whether an agent captures and applies that knowledge. They will record the expert's initial judgment, the criteria underlying it, the information communicated to the agent, the agent's response, and any resulting breakdowns. Where applicable, groups will examine a contrasting case to assess whether the agent applies the elicited guidance consistently.

For example, in an annotation task, an expert might reject an agent's duplicate label because two records represent distinct transactions despite sharing a customer name and date. The group might identify an articulation breakdown if the expert initially struggles to explain this distinction, a transfer breakdown if the agent fails to apply the subsequently articulated criterion to another case, or a visibility breakdown if the agent does not provide enough evidence for the expert to assess its decision. Groups will submit their observations using the shared worksheet, allowing organizers to cluster recurring breakdowns during the break and bring them to the plenary discussion in the second session.

The second session moves from diagnosis to design. It opens with a plenary in which organizers present observations collected during the first session and cluster recurring failures into a preliminary taxonomy of elicitation breakdowns. Participants will review and refine these categories, distinguishing failures of articulation (the expert cannot state the criterion), transfer (a stated criterion is not applied), and visibility (the expert cannot tell whether it was applied). In the design sprint that follows, each group selects a breakdown from the taxonomy and sketches an interaction that would have made it visible early enough for repair.

The final block addresses what counts as evidence that elicitation has succeeded. Since a model's output can appear fluent whether or not the expert's knowledge reached it, apparent success is weak evidence~\cite{johnson2026cultural, agentmediation, imteyaz2026design}. Groups will consider how to assess knowledge transfer in their respective areas, drawing on evidence such as performance on held-out cases, differences between the model's restatement of guidance and the expert's intent, and measures of the resulting data quality. They will also consider how elicited knowledge can remain open to revision as practices develop.

The workshop will produce three outputs for a follow-up publication: a taxonomy of elicitation breakdowns grounded in cases contributed by participants, a set of design sketches pairing each breakdown with an interaction intended to expose it, and a per-area draft of what counts as evidence that tacit knowledge has transferred.

\begin{table*}[tbp]
\centering
\caption{Proposed workshop schedule}
\footnotesize
\begin{tabular}{p{1.8cm} p{12.5cm}}
\toprule
Duration & Activity \\
\midrule
\multicolumn{2}{l}{\textbf{Session I - surfacing (90 minutes)}} \\
\midrule
10 minutes & Opening remarks: objectives, what the first edition surfaced, and the three areas of elicitation. \\
30 minutes & \textbf{Lightning talks:} two minutes per accepted paper, grouped by area. \\
50 minutes & \textbf{Hands-on elicitation exercise:} nine groups of 5--6 participants, with three groups assigned to each data-work area. Each group works through a case with an organizer facilitating, using a shared worksheet to record expert judgments, underlying criteria, agent responses, and elicitation breakdowns. \\
\midrule
\multicolumn{2}{l}{\emph{Coffee break}} \\
\midrule
\multicolumn{2}{l}{\textbf{Session II - diagnosis and design (90 minutes)}} \\
\midrule
25 minutes & \textbf{Plenary:} organizers present a preliminary clustering of observations from the first session. Participants review and refine the taxonomy of elicitation breakdowns, distinguishing failures of articulation, transfer, and visibility. \\
30 minutes & \textbf{Design sprint:} each group selects a breakdown from the taxonomy and sketches an interaction that could make it visible early enough for repair. \\
25 minutes & \textbf{Evidence, provenance, and revision:} groups identify evidence of successful knowledge transfer, such as performance on held-out cases, alignment between the model's restatement and expert intent, and resulting data quality. They also consider how guidance can be revised as practices evolve. \\
10 minutes & \textbf{Wrap up:} consolidation of the taxonomy and design sketches, next steps, and allocation of writing responsibilities. \\
\bottomrule
\end{tabular}
\label{table:schedule}
\end{table*}
\section{Call for Participation}

Data work increasingly runs through LLMs and agents that collect, clean, annotate, and generate data with limited human oversight. What these systems produce depends on knowledge practitioners hold but rarely state: why a record is anomalous, why a label is inappropriate, what a generated example fails to preserve. \textbf{Tacit Data Work}, the second edition of the Co-Data workshop series\footnote{\url{www.codata.design}}, asks how that knowledge can be surfaced, how gaps in it become visible, and how it stays open to revision. We organise the workshop around three areas, data collection and curation, annotation, and synthetic data generation, which differ in how much of an expert's judgment can be anchored to an instance in view. The workshop will combine lightning talks, a hands-on elicitation exercise in parallel groups, and a design sprint, producing a taxonomy of elicitation breakdowns and a set of design sketches. We invite HCI researchers, data-management researchers, and practitioners who do data work in applied domains. Submit a 2-- 4-page paper (a position paper, work-in-progress report, or case study) in the CHI EA format via OpenReview. 
Submissions are reviewed double-blind by at least three program committee members on novelty, provocativeness, and thematic relevance. Accepted papers will be published on the workshop website and in CEUR-WS. We expect approximately 50 participants. At least one author of each accepted paper must register and attend the workshop. Further details: \url{www.codata.design}

\bibliographystyle{ACM-Reference-Format}
\bibliography{sample-base}

@String{Computing = "Computing" }

@String{Computer = "{IEEE} Computer" }

@String{Springer = "Springer-Verlag" }

@article{imteyaz2024gigsense,
  title={GigSense: An LLM-Infused Tool forWorkers' Collective Intelligence},
  author={Imteyaz, Kashif and Flores-Saviaga, Claudia and Savage, Saiph},
  journal={arXiv preprint arXiv:2405.02528},
  year={2024}
}

@inproceedings{wang2024,
  title={Human-LLM collaborative annotation through effective verification of LLM labels},
  author={Wang, Xinru and Kim, Hannah and Rahman, Sajjadur and Mitra, Kushan and Miao, Zhengjie},
  booktitle={Proceedings of the CHI Conference on Human Factors in Computing Systems},
  pages={1--21},
  year={2024}
}

@inproceedings{li2024_2,
  title={A Comparative Study on Annotation Quality of Crowdsourcing and LLM via Label Aggregation},
  author={Li, Jiyi},
  booktitle={ICASSP 2024-2024 IEEE International Conference on Acoustics, Speech and Signal Processing (ICASSP)},
  pages={6525--6529},
  year={2024},
  organization={IEEE}
}

@inproceedings{vargas2021,
  title={Towards human-in-the-loop based query rewriting for exploring datasets},
  author={Vargas-Solar, Genoveva and Farokhnejad, Mehrdad and Espinosa-Oviedo, Javier A},
  booktitle={Proceedings of the Workshops of the EDBT/ICDT 2021 Joint Conference},
  year={2021}
}

@inproceedings{sambasivan2021everyone,
  title={“Everyone wants to do the model work, not the data work”: Data Cascades in High-Stakes AI},
  author={Sambasivan, Nithya and Kapania, Shivani and Highfill, Hannah and Akrong, Diana and Paritosh, Praveen and Aroyo, Lora M},
  booktitle={proceedings of the 2021 CHI Conference on Human Factors in Computing Systems},
  pages={1--15},
  year={2021}
}

@inproceedings{he2024,
author = {He, Zeyu and Huang, Chieh-Yang and Ding, Chien-Kuang Cornelia and Rohatgi, Shaurya and Huang, Ting-Hao Kenneth},
title = {If in a Crowdsourced Data Annotation Pipeline, a GPT-4},
year = {2024},
isbn = {9798400703300},
publisher = {Association for Computing Machinery},
address = {New York, NY, USA},
url = {[https://doi.org/10.1145/3613904.3642834](https://doi.org/10.1145/3613904.3642834)},
doi = {10.1145/3613904.3642834},
booktitle = {Proceedings of the CHI Conference on Human Factors in Computing Systems},
articleno = {1040},
numpages = {25},
location = {Honolulu, HI, USA},
series = {CHI '24}
}

@inproceedings{Yuan2023,
author = {Hsuan Yuan, Chao-Wen and Yu, Tzu-Wei and Pan, Jia-Yu and Lin, Wen-Chieh},
title = {Interactive Visual Exploration of Knowledge Graphs with Embedding-based Guidance},
year = {2023},
isbn = {9781450394222},
publisher = {Association for Computing Machinery},
address = {New York, NY, USA},
url = {https://doi.org/10.1145/3544549.3585596},
doi = {10.1145/3544549.3585596},
booktitle = {Extended Abstracts of the 2023 CHI Conference on Human Factors in Computing Systems},
articleno = {183},
numpages = {8},
location = {Hamburg, Germany},
series = {CHI EA '23}
}

@inproceedings{ZhuCNNXHWMWZTL24,
  author       = {Jun{-}Peng Zhu and
                  Peng Cai and
                  Boyan Niu and
                  Zheming Ni and
                  Kai Xu and
                  Jiajun Huang and
                  Jianwei Wan and
                  Shengbo Ma and
                  Bing Wang and
                  Donghui Zhang and
                  Liu Tang and
                  Qi Liu},
  title        = {Chat2Query: {A} Zero-Shot Automatic Exploratory Data Analysis System
                  with Large Language Models},
  booktitle    = {40th {IEEE} International Conference on Data Engineering, {ICDE} 2024,
                  Utrecht, The Netherlands, May 13-16, 2024},
  pages        = {5429--5432},
  publisher    = {{IEEE}},
  year         = {2024},
  url          = {https://doi.org/10.1109/ICDE60146.2024.00420},
  doi          = {10.1109/ICDE60146.2024.00420},
  bibsource    = {dblp computer science bibliography, https://dblp.org}
}

@inproceedings{goyal2016translucence,
  title={Effects of sensemaking translucence on distributed collaborative analysis},
  author={Goyal, Nitesh and Fussell, Susan R},
  booktitle={Proceedings of the 19th ACM Conference on Computer-Supported Cooperative Work \& Social Computing},
  pages={288--302},
  year={2016}
}

@inproceedings{goyal2024agents,
  title={Designing for Human-Agent Alignment: Understanding what humans want from their agents},
  author={Goyal, Nitesh and Chang, Minsuk and Terry, Michael},
  booktitle={Extended Abstracts of the CHI Conference on Human Factors in Computing Systems},
  pages={1--6},
  year={2024}
}

@article{Schmitt2011Data,
  author  = {Schmitt, C.~P. and Burchinal, M.},
  title   = {Data management practices for collaborative research},
  journal = {Frontiers in Psychiatry},
  year    = {2011},
  month   = jul,
  volume  = {2},
  pages   = {47},
  doi     = {10.3389/fpsyt.2011.00047},
  pmid    = {21811476},
  pmcid   = {PMC3143734},
  url     = {https://www.ncbi.nlm.nih.gov/pmc/articles/PMC3143734/}
}

@article{VanRooy2024Human,
  author  = {Van Rooy, D.},
  title   = {Human--machine collaboration for enhanced decision-making in governance},
  journal = {Data \& Policy},
  year    = {2024},
  volume  = {6},
  pages   = {e60},
  doi     = {10.1017/dap.2024.72},
  url     = {https://www.cambridge.org/core/journals/data-and-policy/article/human-machine-collaboration-for-enhanced-decisionmaking-in-governance/10.1017/dap.2024.72}
}

@article{bach2024unpacking,
  title={Unpacking human-AI interaction in safety-critical industries: a systematic literature review},
  author={Bach, Tita A and Kristiansen, Jenny K and Babic, Aleksandar and Jacovi, Alon},
  journal={IEEE Access},
  year={2024},
  publisher={IEEE}
}

@article{schroder2023telling,
  title={Telling stories with data--A systematic review},
  author={Schr{\"o}der, Kay and Eberhardt, Wiebke and Belavadi, Poornima and Ajdadilish, Batoul and van Haften, Nanette and Overes, Ed and Brouns, Taryn and Valdez, Andr{\'e} Calero},
  journal={arXiv preprint arXiv:2312.01164},
  year={2023}
}

@conference{islam2022,
title = "Data-Driven storytelling through FAIR data: The challenges in discoverability, cross-domain linking and integrating context",
author = "Sharif Islam and Andreas Weber and Sally Chambers and Erzs{\'e}bet T{\'o}th-Czifra and Kerstin Arnold and Henning Schulz",
year = "2022",
month = jun,
day = "2",
language = "English",
note = "DARIAH Annual Event 2022 : Storytelling ; Conference date: 31-05-2022 Through 03-06-2022",
url = "https://annualevent.dariah.eu/",
}

@article{berkane2025llm,
  title        = {LLM-Based Web Data Collection for Research Dataset Creation},
  author       = {Berkane, Thomas and Charpignon, Marie‑Laure and Majumder, Maimuna},
  journal      = {medRxiv},
  year         = {2025},
  doi          = {10.1101/2025.05.23.25328249},
  url          = {https://www.medrxiv.org/content/10.1101/2025.05.23.25328249v1},
  note         = {Preprint, posted 23 May 2025}
}

@inproceedings{Aubin2025llmresearcher,
author = {Aubin Le Qu\'{e}r\'{e}, Marianne and Schroeder, Hope and Randazzo, Casey and Gao, Jie and Epstein, Ziv and Perrault, Simon Tangi and Mimno, David and Barkhuus, Louise and Li, Hanlin},
title = {LLMs as Research Tools: Applications and Evaluations in HCI Data Work},
year = {2024},
isbn = {9798400703317},
publisher = {Association for Computing Machinery},
address = {New York, NY, USA},
url = {https://doi.org/10.1145/3613905.3636301},
doi = {10.1145/3613905.3636301},
booktitle = {Extended Abstracts of the CHI Conference on Human Factors in Computing Systems},
articleno = {479},
numpages = {7},
location = {Honolulu, HI, USA},
series = {CHI EA '24}
}

@inproceedings{siu2024atlas,
    title = "{ATLAS}: A System for {PDF}-centric Human Interaction Data Collection",
    author = "Siu, Alexa  and
      Wang, Zichao  and
      Hoeflich, Joshua  and
      Kapasi, Naman  and
      Nenkova, Ani  and
      Sun, Tong",
    editor = "Chang, Kai-Wei  and
      Lee, Annie  and
      Rajani, Nazneen",
    booktitle = "Proceedings of the 2024 Conference of the North American Chapter of the Association for Computational Linguistics: Human Language Technologies (Volume 3: System Demonstrations)",
    month = jun,
    year = "2024",
    address = "Mexico City, Mexico",
    publisher = "Association for Computational Linguistics",
    url = "https://aclanthology.org/2024.naacl-demo.9/",
    doi = "10.18653/v1/2024.naacl-demo.9",
    pages = "87--96"
}

@article{zhang2024data,
  title={Data cleaning using large language models},
  author={Zhang, Shuo and Huang, Zezhou and Wu, Eugene},
  journal={arXiv preprint arXiv:2410.15547},
  year={2024}
}

@inproceedings{biester2024llmclean,
  title={Llmclean: Context-aware tabular data cleaning via llm-generated ofds},
  author={Biester, Fabian and Abdelaal, Mohamed and Del Gaudio, Daniel},
  booktitle={European Conference on Advances in Databases and Information Systems},
  pages={68--78},
  year={2024},
  organization={Springer}
}

@article{nan2024zero,
author = {Huo, Nan and Cheng, Reynold and Kao, Ben and Ning, Wentao and Haldar, Nur Al Hasan and Li, Xiaodong and Li, Jinyang and Najafi, Mohammad Matin and Li, Tian and Qu, Ge},
title = {ZeroEA: A Zero-Training Entity Alignment Framework via Pre-Trained Language Model},
year = {2024},
issue_date = {March 2024},
publisher = {VLDB Endowment},
volume = {17},
number = {7},
issn = {2150-8097},
url = {https://doi.org/10.14778/3654621.3654640},
doi = {10.14778/3654621.3654640},
journal = {Proc. VLDB Endow.},
month = mar,
pages = {1765–1774},
numpages = {10}
}

@article{frohling2024,
  title={Personas with Attitudes: Controlling LLMs for Diverse Data Annotation},
  author={Fr{\"o}hling, Leon and Demartini, Gianluca and Assenmacher, Dennis},
  journal={arXiv preprint arXiv:2410.11745},
  year={2024}
}

@article{zhu2024,
  title={CORAL: Collaborative Automatic Labeling System based on Large Language Models},
  author={Zhu, Zhen and Wang, Yibo and Yang, Shouqing and Long, Lin and Wu, Runze and Tang, Xiu and Zhao, Junbo and Wang, Haobo},
  journal={Proceedings of the VLDB Endowment},
  volume={17},
  number={12},
  pages={4401--4404},
  year={2024},
  publisher={VLDB Endowment}
}

@article{hollan2000distributed,
  title={Distributed cognition: toward a new foundation for human-computer interaction research},
  author={Hollan, James and Hutchins, Edwin and Kirsh, David},
  journal={ACM Transactions on Computer-Human Interaction (TOCHI)},
  volume={7},
  number={2},
  pages={174--196},
  year={2000},
  publisher={ACM New York, NY, USA}
}

@incollection{klein2005common,
author    = {Klein, Gary and Feltovich, Paul J. and Bradshaw, Jeffrey M. and Woods, David D.},
title     = {Common ground and coordination in joint activity},
booktitle = {Organizational Simulation},
editor    = {Rouse, William B. and Boff, Kenneth R.},
pages     = {139--184},
year      = {2005},
publisher = {Wiley}
}

@inproceedings{pachera2026co,
  title={Co-Data: Cultivating Effective Human-LLM Collaboration for Collaborative Data Processing},
  author={Pachera, Amedeo and Mauri, Andrea and Imteyaz, Kashif and Yang, Jie and Umuhoza, Eric and Bonifati, Angela and Lahav, Michal and Goyal, Nitesh},
  booktitle={Proceedings of the Extended Abstracts of the 2026 CHI Conference on Human Factors in Computing Systems},
  pages={1--7},
  year={2026}
}

@article{zou2025llmhas,
author  = {Zou, Henry Peng and Huang, Wei-Chieh and Wu, Yaozu and Guo, Jizhou and Chen, Yankai and Miao, Chunyu and Nguyen, Hoang and Zhou, Yue and Zhang, Weizhi and Fang, Liancheng and Zhang,
Hanrong and Wang, Fangxin and Zhang, Pengfei and Wang, Huacan and He, Langzhou and Li, Yangning and Li, Dongyuan and Jiang, Renhe and Liu, Xue and Yu, Philip S.},
title   = {LLM-Based Human-Agent Collaboration and Interaction Systems: A Survey},
journal = {arXiv preprint arXiv:2505.00753},
year    = {2025},
note    = {Accepted to ACL 2026 Findings}
}

@article{yang2026evods,
author  = {Yang, Zherui and Liu, Fan and Ning, Yansong and Liu, Hao},
title   = {EvoDS: Self-Evolving Autonomous Data Science Agent with Skill Learning and Context Management},
journal = {arXiv preprint arXiv:2606.03841},
year    = {2026},
note    = {Accepted to KDD 2026}
}

@article{liu2025datagovbench,
author  = {Liu, Zhou and Han, Zhaoyang and Yan, Guochen and Liang, Hao and Zeng, Bohan and Chen, Xing and Song, Yuanfeng and Zhang, Wentao},
title   = {DataGovBench: Benchmarking LLM Agents for Real-World Data Governance Workflows},
journal = {arXiv preprint arXiv:2512.04416},
year    = {2025}
}

@inproceedings{johnson2026cultural,
    title     = {Evaluating {AI}-Generated Images of Cultural Artifacts with
                 Community-Informed Rubrics},
    author    = {Johnson, Nari and Sudharsan, Deepthi and Hamna and Dalal, Samantha
                 and Holroyd, Theo and Thieme, Anja and Heidari, Hoda and
                 Massiceti, Daniela and Wortman Vaughan, Jennifer and Morrison, Cecily},
    booktitle = {Proceedings of the 2026 ACM Conference on Fairness, Accountability,
                 and Transparency (FAccT '26)},
    year      = {2026},
    publisher = {ACM},
    doi       = {10.1145/3805689.3812222},
    eprint    = {2604.02406},
    archivePrefix = {arXiv}
  }

@inproceedings{harimetacogntion,
author = {Ramesh, Shri Harini and Daneshzand, Foroozan and Rashidi, Babak and Raj, Shriti and Subramonyam, Hariharan and Rajabiyazdi, Fateme},
title = {Metacognitive Demands and Strategies While Using Off-The-Shelf AI Conversational Agents for Health Information Seeking},
year = {2026},
isbn = {9798400722783},
publisher = {Association for Computing Machinery},
address = {New York, NY, USA},
url = {https://doi.org/10.1145/3772318.3791647},
doi = {10.1145/3772318.3791647},
booktitle = {Proceedings of the 2026 CHI Conference on Human Factors in Computing Systems},
articleno = {28},
numpages = {16},
location = {
},
series = {CHI '26}
}

@article{flavell1979metacognition,
  title={Metacognition and cognitive monitoring: A new area of cognitive--developmental inquiry.},
  author={Flavell, John H},
  journal={American psychologist},
  volume={34},
  number={10},
  pages={906},
  year={1979},
  publisher={American Psychological Association}
  }

@inproceedings{long2024,
    title = "On {LLM}s-Driven Synthetic Data Generation, Curation, and Evaluation: A Survey",
    author = "Long, Lin  and
      Wang, Rui  and
      Xiao, Ruixuan  and
      Zhao, Junbo  and
      Ding, Xiao  and
      Chen, Gang  and
      Wang, Haobo",
    editor = "Ku, Lun-Wei  and
      Martins, Andre  and
      Srikumar, Vivek",
    booktitle = "Findings of the Association for Computational Linguistics: ACL 2024",
    month = aug,
    year = "2024",
    address = "Bangkok, Thailand",
    publisher = "Association for Computational Linguistics",
    url = "https://aclanthology.org/2024.findings-acl.658/",
    doi = "10.18653/v1/2024.findings-acl.658",
    pages = "11065--11082",
}

@incollection{agentmediation,
  title={" Nobody Did This": Contribution, Originality, and Accountability in Agent-Mediated Collaboration},
  author={Imteyaz, Kashif and Rifat, Mohammad Rashidujjaman and Ramesh, Divya and Rick, Steven R and Hosio, Simo and Sandhaus, Hauke and Sarkar, Advait and Riedl, Christoph and Savage, Saiph},
  booktitle={Proceedings of the 2026 Companion of the Computer-Supported Cooperative Work and Social Computing},
  pages={723--727},
  year={2026}
}

@inproceedings{collaborativeagent,
  title={Co-Designing Collaborative Generative AI Tools for Freelancers},
  author={Imteyaz, Kashif and Muller, Michael and Flores-Saviaga, Claudia and Savage, Saiph},
  booktitle={Proceedings of the 2026 CHI Conference on Human Factors in Computing Systems},
  pages={1--21},
  year={2026}
}

@inproceedings{advaitmetacognitive,
  title={The metacognitive demands and opportunities of generative AI},
  author={Tankelevitch, Lev and Kewenig, Viktor and Simkute, Auste and Scott, Ava Elizabeth and Sarkar, Advait and Sellen, Abigail and Rintel, Sean},
  booktitle={Proceedings of the 2024 CHI conference on human factors in computing systems},
  pages={1--24},
  year={2024}
}

@inproceedings{imteyaz2026upskilling,
  title={Upskilling with Generative AI: Practices and Challenges for Freelance Knowledge Workers},
  author={Imteyaz, Kashif and Lopez, Isabel and Rajpal, Nakul and Shin, Hunjun and Savage, Saiph},
  booktitle={Proceedings of the 5th Annual Symposium on Human-Computer Interaction for Work},
  pages={1--18},
  year={2026}
}

@inproceedings{imteyaz2026design,
  title={Design Theater: Evaluating the Gap Between User-Facing Design Reasoning and Implementation in Generative UI Tools},
  author={Imteyaz, Kashif and Imteyaz, Kaif and Rajpal, Nakul and Shaikh, Kaif and Muller, Michael and Savage, Saiph},
  booktitle={Proceedings of the AAAI/ACM Conference on AI, Ethics, and Society},
  volume={9},
  number={2},
  pages={1325--1337},
  year={2026}
}

@article{Johnson2014CoactiveDesign,
  author  = {Johnson, Matthew and Bradshaw, Jeffrey M. and Feltovich, Paul J. and
             Jonker, Catholijn M. and van Riemsdijk, M. Birna and Sierhuis, Maarten},
  title   = {Coactive Design: Designing Support for Interdependence in Joint Activity},
  journal = {Journal of Human-Robot Interaction},
  volume  = {3},
  number  = {1},
  pages   = {43--69},
  year    = {2014},
  doi     = {10.5898/JHRI.3.1.Johnson}
}

@incollection{nelson1990metamemory,
  title={Metamemory: A theoretical framework and new findings},
  author={Nelson, Thomas O},
  booktitle={Psychology of learning and motivation},
  volume={26},
  pages={125--173},
  year={1990},
  publisher={Elsevier}
}

@inproceedings{wan2023everyone,
  title     = {Everyone's Voice Matters: Quantifying Annotation Disagreement Using Demographic Information},
  author    = {Wan, Runmin and Kim, Jihyun and Kang, Dongyeop},
  booktitle = {Proceedings of the AAAI Conference on Artificial Intelligence},
  volume    = {37},
  number    = {12},
  pages     = {14523--14530},
  year      = {2023},
  doi       = {10.1609/aaai.v37i12.26698}
}

@article{schaekermann2018resolvable,
  title      = {Resolvable vs. Irresolvable Disagreement: A Study on Worker Deliberation in Crowd Work},
  author     = {Schaekermann, Mike and Goh, Joslin and Larson, Kate and Law, Edith},
  journal    = {Proceedings of the ACM on Human-Computer Interaction},
  volume     = {2},
  number     = {CSCW},
  articleno  = {154},
  pages      = {1--19},
  year       = {2018},
  publisher  = {ACM New York, NY, USA},
  doi        = {10.1145/3274423}
}

@article{chen2023judgment,
  title      = {Judgment Sieve: Reducing Uncertainty in Group Judgments through Interventions Targeting Ambiguity versus Disagreement},
  author     = {Chen, Quan Ze and Zhang, Amy X.},
  journal    = {Proceedings of the ACM on Human-Computer Interaction},
  volume     = {7},
  number     = {CSCW2},
  articleno  = {365},
  pages      = {1--26},
  year       = {2023},
  publisher  = {ACM New York, NY, USA},
  doi        = {10.1145/3610074}
}


\end{document}